\documentclass[aps,prd,preprint,eqsecnum,nofootinbib,showkeys,showpacs,groupedaddress,a4paper,byrevtex]{revtex4-1}
\usepackage{graphicx, subfigure}
\usepackage{amsthm,amssymb,amsmath,amsfonts,bm}

\DeclareMathOperator{\sign}{ sgn}
\usepackage{multirow}
\begin{document}
\vspace{-5cm}
\title{Critical mass ratios for two-component three-body bosonic system with 
 contact interactions}

\author{O.~I.~Kartavtsev}\email{oik@nusun.jinr.ru}
\author{A.~V.~Malykh}\email{maw@theor.jinr.ru}
\affiliation{Joint Institute for Nuclear Research, Dubna, 141980, Russia} 
\date{\today}

\begin{abstract} 
The three-body system with two identical bosons of mass $m$ and a distinct 
particle of mass $m_1$ in the universal low-energy limit 
of zero-range two-body interaction is studied in different $L^P$ sectors 
of total angular momentum $L$ and parity $P$. 
The interaction of identical bosons is taken into account. 
The case of negative values of $m_1$ under condition $m_1+2m<0$ is
added to the consideration of the usual case of positive mass values. 
Three critical values of the mass ratio $\mu_r$, $\mu_e$ and 
$\mu_c$ ($0<|\mu_r|<|\mu_e|<|\mu_c|$), which split the mass ratio values into 
intervals with a different definition of self-adjoint three-body Hamiltonian
described in this articles, are calculated.   
For example, for $|m/m_1|\ge |\mu_c|$ there is an Efimov effect, 
for $ |\mu_r| < |m/m_1| \le |\mu_c| $ an additional parameter 
$ b $ determining the wave function near the triple-collision point is 
required by the self-adjointness of the Hamiltonian; for $|m/m_1|<|\mu_r|$ no 
additional parameter is needed. 
In the case of zero interaction of identical particles it is important to 
mention that three-body results obtained for a fermionic (bosonic) system 
with positive mass-ratio $m/m_1$ and for a bosonic system with negative 
mass-ratio $ (m/m_1)^* = -m/m_1 \ / (1+2 \  m/m_1) $ are the same for odd (even) $L$.

\end{abstract}


\maketitle

\section{Introduction}
\label{Introduction}
Two-component ultra-cold quantum gases has attracted much 
attention~\cite{Ospelkaus06,Fratini12,Iskin06,Levinsen09,Mathy11,Alzetto12,Jag14}. 
At low energy, the zero-range model (ZRM) is a good approximation for 
description of the short-range interaction between particles in such 
systems. 
Moreover, it allows to describe interaction via one parameter, for example, 
a two-body scattering length $a$, which can be taken as a scale. 

There are investigations in the framework of ZRM of the system with two 
identical particles (bosons or fermions) and a distinct one for 
different $L^P$ sectors of angular momentum $L$ and parity $P$, 
for example~\cite{Kartavtsev07,Petrov03,Kartavtsev16,Kartavtsev19}.
As it was already pointed out, there are four regions of the mass ratios,
$0 < m/m_1 \le \mu_r$, $\mu_r < m/m_1 \le \mu_e$, $\mu_e < m/m_1 \le \mu_c$ 
and $\mu_c \le m/m_1 $ ($ \mu_r\approx 8.619 $, $ \mu_e\approx 12.313 $ and 
$ \mu_c\approx 13.607 $ for $L^P=1^-$, $ \mu_r \approx 32.948 $, $\mu_e=37.199 $ and $\mu_c \approx 38.630 $ for $L^P=2^+$,~etc.). 
For $0 < m/m_1 \le \mu_r$ formal three-body Hamiltonian is self-consistent~\cite{Kartavtsev07}. 
For $\mu_r < m/m_1 \le \mu_e$ and $\mu_e < m/m_1 \le \mu_c$ the formal 
construction of the Hamiltonian does not obviously provide an unambiguous 
definition of the three-body problem; in particular, an additional parameter, 
which determines the wave function in the vicinity of the triple-collision 
point (TCP) is required. 
For $m/m_1 \ge \mu_c$ there is an Efimov effect with an infinite number of 
the bound states~\cite{Efimov73}. 
The necessity of correct formulation of the three-body problem for 
$\mu_r < m/m_1 \le \mu_c$, was indicated in both 
physical~\cite{Nishida08,Safavi-Naini13,Kartavtsev14} and 
mathematical~\cite{Minlos11a,Minlos12,Minlos14,Minlos14a,Correggi12,Correggi15,Correggi15a} 
papers and was done in~\cite{Kartavtsev19}. 
The obtained results assumed an absence of the interaction between identical 
particles that partly justified in the universal low-energy limit, as 
the interaction between two identical fermions is forbidden in the s-wave 
and is strongly suppressed between two heavy bosons in the states with 
$L > 0$.

One of the aims of this report is to take into account the interaction 
between identical bosons.
Then, besides the case of three positive masses, it is interesting to 
consider the case of one negative and two positive masses.
Under condition of the negative total mass, the kinetic energy remains 
positively defined in the center of mass frame, which is common in the 
condensed matter problems described theoretically  in~\cite{Khamehchi17,Li17,Scazza17,Vale21,Lin21,Zhao20,Frolian22,Zhang23}  
and experimentally in~\cite{Anker05} .
The correct formulation of the three-body problem was done following 
to~\cite{Kartavtsev16,Kartavtsev19}, including calculation of  
parameters of the additional three-body boundary condition 
($\tilde{\gamma}$ and $q$) determining the behaviour of the wave function 
in the triple collision point and including calculation of the critical mass 
ratios $\mu_r$, $\mu_e$, $\mu_c$.

\section{Outline of the approach}
\label{approach}
Consider three particles of mass $m_i$ ($i=1,2,3$) interacting 
with each other via the zero-range potentials, which is completely 
defined by the two-body scattering length $ a_i $  in each pair 
of particles $j$ and $k$.

In the center-of-mass frame, the scaled Jacobi variables are introduced by 
\begin{eqnarray} \label{xy}
&&{\mathbf x_i} = \displaystyle\sqrt{2\mu_i} \left({\mathbf r}_j
- {\mathbf r}_k \right)\ , \quad {\mathbf y}_i =
\displaystyle\sqrt{2\tilde\mu_i} \left({\mathbf r}_i - \frac{m_j
{\mathbf r}_j + m_k {\mathbf r}_k}{m_j + m_k} \right)\ ,
\end{eqnarray}
where $ {\mathbf r}_i $ is the position vector of the $ i $-th particle, 
the reduced masses are defined as 
\begin{eqnarray}
\label{mu} \mu_i = \displaystyle m_j m_k/(m_j + m_k)\ , \quad
\tilde{\mu}_i = \displaystyle m_i (m_j + m_k)/M\ 
\end{eqnarray}
and $M=m_i+m_j+m_k$. 
Different sets of Jacobi variables are connected as
\begin{eqnarray}\label{xy_meth}
{\mathbf x}_i=-\sin\omega_k {\mathbf x}_j+\cos\omega_k {\mathbf
y}_j\ ,\quad {\mathbf y}_i=-\cos\omega_k{\mathbf
x}_j-\sin\omega_k{\mathbf y}_j
\end{eqnarray}
where $ \tan\omega_{k} =P\{ijk\} \sqrt{\frac{m_i m_j}{m_k M}}$, in which 
$P\{ijk\}$ is a sign of permutation $\{ijk\}$ to $\{123\}$. 
The angles $\omega_k$ are related to each other as
$\displaystyle\sum_{i=1}^3\omega_{i}=\pi/2$, therefore, only two of 
$\omega_k$ are independent. 

The three-body wave function satisfies the equation 
\begin{equation}
\label{shred_xy}
\left[\Delta_{{\bf x}} + \Delta_{{\bf y}} + E \right] 
\Psi ({\bf x}, {\bf y}) = 0  
\end{equation} 
in the arbitrary set of Jacobi variable, which index will 
be omitted in the following, and satisfies the three boundary 
conditions of the form
\begin{equation}\label{bound1}
\lim_{x_{i} \rightarrow 0}\frac{\partial \ln
(x_{i}\Psi)} {\partial x_{i}}=-\frac{1}{\tilde{a}_{i}}\, ,
\end{equation}
which describe the zero-range interaction of particles $ j $ and $ k $, 
where  $\tilde{a}_{i} = a_{i} \sqrt{2\mu_{i}}$. 
It is convenient to use units $\hbar = |a_{i}| = 2 \mu_{i} = 1$, for 
which the two-body binding energy in a pair of particle j and k equals 
to one, i.~e., $\varepsilon^{jk}_2 = 1$.
The problem defined by~(\ref{shred_xy}) and~(\ref{bound1}) depends 
on parameters, two mass ratios and the scaled scattering lengths 
$\tilde{a}_j$, $\tilde{a}_k$ and $\sign(\tilde{a}_{i})$. 

In the two-component system with identical particles $2$ and $3$, one 
uses a notations $m = m_2 = m_3 $ and $m_1$ for masses of identical 
particles and distinct one and $\tilde{a}=\tilde{a}_2 = \tilde{a}_3$ 
and  $\tilde{a}_1$ for the scaled scattering lengths describing 
the interaction of different type of particles and identical one.
The value $\tilde{a}$ can be taken as a scale of distance,~i.e., 
$|\tilde{a}|=1$. 
The kinematic angle $\omega_1$ is denoted as $\omega$, where 
$\sin\omega= \displaystyle\left(1+\frac{m_1}{m}\right)^{-1}$, another  
kinematic angles $\omega_2=\omega_3$ connected with $\omega$ as 
$\omega_3=\displaystyle\frac{\pi}{4}-\frac{\omega}{2}$ and satisfy to 
$\cot\omega_3=\displaystyle\sqrt{1+2\frac{m}{m_1}}$. 
Note that the additional symmetry appears in the two-component system, 
namely, the wave function $ \Psi({\mathbf x}, {\mathbf y}) $ is symmetrical 
under the permutation of identical particles. 
Therefore, action of permutation operator of identical particles 
$ {\mathcal P}_{\mathrm s} $ in terms of the Jacobi variables  has a form
\begin{equation}
\label{xy_w}
{\mathcal P}_{\mathrm s} \left(
\begin{array}{c}
{\mathbf x} \\ 
{\mathbf y}
\end{array} \right) = 
\left(
\begin{array}{cr}
-\sin\omega & \cos\omega \\ 
-\cos\omega & -\sin\omega
\end{array} \right)
\left(
\begin{array}{c}
{\mathbf x} \\ 
{\mathbf y}
\end{array} \right)\ 
\end{equation} 
and its eigenvalue 
${\mathrm P}_{\mathrm s} = -1$ (${\mathrm P}_{\mathrm s} = 1$) indicates 
if the identical particles are fermions (bosons). 
As a result, the formal Hamiltonian defined by 
Eqs.~(\ref{shred_xy}),~(\ref{bound1}) depends on three parameters,  
$\tilde{a}_1 $,  $\frac{m}{m_1}$ and $\sign(\tilde{a})$, and 
symmetry parameter of identical particles ${\mathrm P}_{\mathrm s}$ . 

The total angular momentum $ L $ and its projection {\it $ M $} are 
the conserved quantum numbers labelling the solutions. 
For $ s $-wave zero-range interaction, only the states of $ {\mathrm P} $ 
and $ L $ odd or even simultaneously, i.~e., for $ {\mathrm P} = (-)^L $, 
are of interest, otherwise one comes to the trivial problem of three 
non-interacting particles. 
In addition, the system's properties do not depend on {\it $ M $} and 
the three-body problem is formally defined for different $ L \ge 0 $ 
by the Hamiltonian given by~(\ref{shred_xy}) and~(\ref{bound1}). 
As it will be discussed below, this formal definition becomes incomplete 
for the mass ratios exceeding some critical values and requires more 
refinement treatment, in particular, an additional boundary condition 
should be imposed in the triple-collision point $ \rho \to 0 $ (TCP).

\section{Hyper-radial equations}
\label{Hyper-radial_equations} 

One introduces the hyper-radius $ \rho $ ($0<\rho <\infty$) and 
hyper-angular variables on a hyper-sphere  
$ \{\Omega \} = \{ \alpha, \hat{\mathbf x}, \hat{\mathbf y} \} $, which 
are defined by $ x = \rho\cos\alpha $, $ y = \rho \sin \alpha $ and 
$\hat{\mathbf x} = {\mathbf x}/x$, and $\hat{\mathbf y} = {\mathbf y}/y $. 
The total wave function is expanded in a set of functions 
$ \Phi_n(\Omega; \rho) $, which are the solutions of an auxiliary 
eigenvalue problem on a hyper-sphere (for fixed $ \rho $), 
\begin{equation}
\label{Psi}
\displaystyle
\Psi ({\mathbf x}, {\mathbf y}) = \rho^{-5/2} \sum_{n = 1}^{\infty} 
f_n(\rho) \Phi_n(\Omega; \rho)\, . 
\end{equation}

The functions $ \Phi_n(\Omega; \rho) $  satisfy the equation 
\begin{equation}
\label{eqonhypershere}
\left[\Lambda^2 - \varepsilon_n \right] 
\Phi_n(\alpha, \hat{\mathbf x}, \hat{\mathbf y}; \rho) = 0 \ , 
\end{equation} 
where $\Lambda^2=-\dfrac{1}{\sin^2 2\alpha }
\dfrac{\partial}{\partial \alpha } \left( \sin^2 2 \alpha 
\dfrac{\partial}{\partial \alpha } \right) + 
\dfrac{1}{\sin^2\alpha }\Delta_{\hat{\mathbf x}} + 
\dfrac{1}{\cos^2\alpha }\Delta_{\hat{\mathbf y}}$ and 
$\varepsilon_n = \gamma_n^2 - 4$, and the boundary conditions with 
$i = 1, 2, 3$
\begin{equation} 
\label{bch}
\lim_{\alpha_i \rightarrow \pi/2} \frac{\partial\log\left[ (\alpha_i - \pi/2) 
\Phi_n(\alpha_i, \hat{\mathbf x}, \hat{\mathbf y}; \rho) \right] }
{\partial\alpha_i }  = \dfrac{\rho}{\tilde{a}_i} \ . 
\end{equation}
The eigenfunctions on a hyper-sphere $\Phi_n$ inherit symmetry of the 
total wave function $ \Psi({\mathbf x}, {\mathbf y}) $ and should be 
determined in different sectors of the conserved quantum numbers $ L $, 
$P$ (and $ {\mathrm P}_{\mathrm s} $ for two component system). 
Therefore, $\Phi_n$ can be taken in the form
\begin{eqnarray}
\label{faddeev}
\Phi_n(\Omega; \rho)=\sum_{i=1}^3 c_{in} \, Y_{LM}(\hat{\mathbf y_i}) \,
\frac{\varphi_{\gamma_n}^L(\alpha_i) }{\sin 2\alpha_i}\, ,
\end{eqnarray}  
where $Y_{LM}(\hat{\mathbf y})$ is the spherical function, $c_{in}$ 
are constants. 
The eigenvalue problem~(\ref{eqonhypershere}) and~(\ref{bch}) transforms 
to
\begin{equation}
\label{eqonhyp1}
\left[\frac{\partial^2}{\partial \alpha_i^2} - \frac{L(L + 1)}{\sin^2\alpha_i}
 + \gamma^2_n(\rho)\right]\varphi_{\gamma_n}^L(\alpha_i) = 0 \  
\end{equation} 
and the boundary conditions $\varphi_{\gamma_n}^L(0) = 0$ and 
\begin{equation}\label{bconhyp}
c_{in}\lim_{\alpha_i\rightarrow \pi/2}
\left(\frac{\partial}{\partial\alpha_i} - \frac{\rho}{\tilde{a}_i} \right) 
\varphi_{\gamma_n}^L(\alpha_i) = 
2 (-)^L\left[
c_{jn}\dfrac{\varphi_{\gamma_n}^L(\omega_k)}{\sin 2\omega_k}
+c_{kn}\dfrac{\varphi_{\gamma_n}^L(\omega_j)}{\sin 2\omega_j} \right]
\end{equation}
following from $Y_{LM}(-\hat{\mathbf y}) =(-1)^L Y_{LM}(\hat{\mathbf y})$ 
and relations $\hat{y}_j\to-\hat{y_i}$  $\alpha_j\to\omega_k$,
$\hat{y_k}\to-\hat{y}_i$, $\alpha_k\to\omega_j$ in the limit 
$\alpha_i\to \pi/2$. 
These relations follow from the angular connection 
$\cos 2\alpha_i = - \cos 2\phi_{ij} \cos 2\alpha_j - 
\sin 2 \phi_{ij} \sin 2 \alpha_j \cos\theta_j$ of~(\ref{xy_meth}),
where $\theta_j$ ($0<\theta_j\leq\pi$) angle between
${\mathbf x}_j$ and ${\mathbf y}_j$, i.e., 
$\cos\theta_j = ({\hat	{\mathbf x}}_j {\hat {\mathbf y}}_j)$.
Eq.~(\ref{bconhyp}) is a linear system of three equations with three
unknown coefficients $c_{in}$ and it has three roots for arbitrary case.
 
The functions satisfying Eq.~(\ref{eqonhyp1}) and the zero boundary 
condition are straightforwardly expressed~\cite{Bateman53} via the 
Legendre function $\varphi_{\gamma_n}^L(\alpha) \sim\sqrt{\sin\alpha} 
Q_{\gamma_n(\rho) - 1/2}^{L + 1/2} (\cos\alpha ) $, which can be written 
as a finite sum
\begin{equation}
\label{varphi}
\varphi_{\gamma}^L(\alpha ) = \frac{\pi}{\sin\pi\gamma}
 \left( \sin\alpha\right)^{L + 1} 
 \left( \frac{1}{\sin \alpha }\dfrac{d}{d \alpha }\right)^L 
 \frac{\sin\gamma\alpha}{\sin\alpha} \ .
\end{equation}
Taking into account the properties of $\varphi_{\gamma}^L $ for 
$ \alpha = \pi/2 $, namely, 
$\displaystyle\frac{d \varphi_{\gamma}^L(\alpha )}{d \alpha} 
\Big|_{\alpha = \pi/2} =  \varphi_{\gamma}^{L + 1}(\pi/2)$ 
one comes to system of transcendental equations
\begin{equation}\label{transeq}
c_{in}\left[\dfrac{\rho}{\tilde{a}_i}\  \varphi^L_{\gamma_n} (\pi/2) - 
\varphi^{L + 1}_{ \gamma_n} (\pi/2)\right] + 2(-1)^L \left[
c_{jn}\dfrac{\varphi_{\gamma_n}^L(\omega_k)}{\sin 2\omega_k}
+c_{kn}\dfrac{\varphi_{\gamma_n}^L(\omega_j)}{\sin 2\omega_j} \right]=0\, ,
\end{equation}
where $\{i,j,k\}$ is an odd permutation of $\{1,2,3\}$. 
As a result, the transcendental equation for $\gamma(\rho)$ with eigenvalues $\gamma_n(\rho)$ reads as
\begin{eqnarray}
\label{treq}
\left\vert 
\begin{array}{l}
S_1\quad T_3 \quad T_2\\
T_3\quad S_2 \quad T_1\\
T_2\quad T_1 \quad S_3\\
\end{array}
\right\vert =0 \, 
\end{eqnarray} 
or $S_1S_2S_3+2T_1T_2T_3-\sum_i S_iT_i^2=0$, where 
$S_i = \dfrac{\rho}{\tilde{a}_i}\  \varphi^L_{\gamma} (\pi/2) - 
\varphi^{L + 1}_{ \gamma} (\pi/2)$, $\ T_i=2(-1)^L
\dfrac{\varphi_{\gamma}^L(\omega_i)}{\sin 2\omega_i} $. 
The equivalent equation can be obtained for functions 
$\xi_i=\frac{S_i T_i}{T_j T_k}$, namely,
$\xi_i \xi_j \xi_k - \xi_i - \xi_j - \xi_k + 2=0$.

For two-component system with $T_3 = T_2 = T$, $S_2 = S_3 = S$, i.e., 
$\xi_2 = \xi_3 = \xi$, the transcendental equation can be 
written as a product 
\begin{equation}\label{treq2id}
(S_1 [S +  T_1] -2 T^2) (S -  T_1) = 0\, ,
\end{equation}
which leads to the transcendental equations $S_1 (S + T_1) -2 T^2 = 0$ 
(or $\xi_1 (1 + \xi)-2=0$) and $S-T_1=0$ (or $\xi=1$),  
corresponding  to bosonic and fermionic systems, respectively. 
The transcendental equation for bosonic system is a quadratic equation in 
respect of $\rho$ and, as follows from~(\ref{treq2id}), it can be written 
in terms of functions $\varphi^L_{\gamma} (\alpha)$ 
\begin{eqnarray}\nonumber
&&\dfrac{\rho}{\tilde{a}}=\dfrac{1}{2\varphi^L_{\gamma} (\pi/2)} 
\left[ \varphi^{L + 1}_{ \gamma} (\pi/2)  
\left(1+\dfrac{\tilde{a}_1}{\tilde{a}}\right) - 
\frac{2 (-)^L}{\sin 2\omega}\varphi^L_{\gamma}(\omega)\pm  \right.\\
&&\left. \sqrt{\left[\varphi^{L + 1}_{ \gamma} (\pi/2) 
\left(1-\dfrac{\tilde{a}_1}{\tilde{a}}\right) - 
\frac{2 (-)^L\varphi^L_{\gamma}(\omega)}{\sin 2\omega}\right]^2 + 
32\dfrac{\tilde{a}_1}{\tilde{a}} 
\left[\frac{\varphi^L_{\gamma} 
\left(\displaystyle \frac{\pi}{4}-\frac{\omega}{2}\right)}
{\cos \omega}\right]^2}\right]\, .
\label{transcbos2}
\end{eqnarray}
It can be simplified for the case $\tilde{a}_1=\tilde{a}$ (where the 
thresholds in pair of different and distinct particles coincide), namely,  
\begin{eqnarray}
\dfrac{\rho}{\tilde{a}}\varphi^L_{\gamma} (\pi/2) = 
\varphi^{L + 1}_{ \gamma} (\pi/2)  
- \frac{ (-)^L\varphi^L_{\gamma}(\omega)}{\sin 2\omega} \pm   
\sqrt{\left[\frac{\varphi^L_{\gamma}(\omega)}{\sin 2\omega}\right]^2 + 
8 \left[\frac{\varphi^L_{\gamma}\left(\frac{\pi}{4}-\frac{\omega}{2}\right)}
{\cos \omega}\right]^2}\, .
\label{transcbos2aa1}
\end{eqnarray}

When the interaction of identical particles is not taken into account 
(as was studied in~\cite{Kartavtsev19}), which is obvious for zero-range 
interaction of fermions, the transcendental equation reads 
\begin{equation}\label{transc_1int}
\dfrac{\rho}{\tilde{a}}\ \varphi^L_{\gamma} (\pi/2) = 
\varphi^{L + 1}_{ \gamma} (\pi/2) - 
\frac{2 (-)^L\,P_s}{\sin 2\omega}\varphi^L_{\gamma}(\omega)\, ,
\end{equation}
as follows from~(\ref{treq2id}) in the limit $\tilde{a}_1 \to 0$. 
As expected, Eqs.~(\ref{transc_1int}) coincides with~\cite{Kartavtsev19}.

As follows from Eqs.~(\ref{transcbos2}),~(\ref{transc_1int})  and 
the implicit form of $\varphi^0_\gamma(\alpha) = \sin\gamma\alpha$
and $\varphi^1_\gamma(\alpha) = \gamma \cos\gamma
\alpha - \cot\alpha \sin\gamma\alpha$~(\ref{varphi}), 
for the particular value of total angular momentum and parity 
$ L^P = 0^+$ the transcendental equation reads as 
\begin{eqnarray}\nonumber
\hspace{-.5cm}&&\dfrac{\rho}{\tilde{a}}\sin\gamma\frac{\pi}{2}=
\left(1 + \frac{\tilde{a_1}}{\tilde{a}}\right)
\frac{\gamma}{2}\cos\gamma\frac{\pi}{2} - 
\dfrac{\sin\gamma\omega}{\sin2\omega} \pm\\
\hspace{-.5cm}&&\sqrt{\left[
\frac{\gamma}{2}\left(1-\frac{\tilde{a_1}}{\tilde{a}}\right)\cos\gamma\frac{\pi}{2}-
\dfrac{\sin\gamma\omega}{\sin2\omega}
\right]^2
+8\frac{\tilde{a_1}}{\tilde{a}}
\left[
\dfrac{\sin\gamma\left(\frac{\pi}{4}-\frac{\omega}{2}\right)}{\cos \omega}
\right]^2}
\label{transeqL0}
\end{eqnarray}
 for $\tilde{a}_1 \neq 0$ and 
\begin{eqnarray}
\hspace{-.5cm}&&\dfrac{\rho}{\tilde{a}}\sin\gamma\frac{\pi}{2}=
\gamma\cos\gamma\frac{\pi}{2}-P_s
\dfrac{2\sin\gamma\omega}{\sin2\omega}
\label{transeqL0_1int}
\end{eqnarray}
for $\tilde{a}_1 = 0$. 
Analogously, for $(m/m_1)_{lb}^-$ the transcendental equation reads as 
\begin{eqnarray}\nonumber
\hspace{-2.1cm}&&\dfrac{\rho}{\tilde{a}}\cos\gamma\frac{\pi}{2}=
\frac{1-\gamma^2}{2\gamma}\left(1+\frac{\tilde{a_1}}{\tilde{a}}\right)\sin\gamma\frac{\pi}{2}+
\dfrac{\cos\gamma\omega}{\sin2\omega}-
\dfrac{\sin\gamma\omega}{2\gamma\sin^2\omega}
\pm\\
\hspace{-1.9cm}&&\sqrt{\left[
\frac{1-\gamma^2}{2\gamma}\left(1-\frac{\tilde{a_1}}{\tilde{a}}\right)\sin\gamma\frac{\pi}{2}+
\dfrac{\cos\gamma\omega}{\sin2\omega}-
\dfrac{\sin\gamma\omega}{2\gamma\sin^2\omega}
\right]^2
+2\frac{\tilde{a_1}}{\tilde{a}}
\left[
\dfrac{\cos\gamma\left(\frac{\pi}{4}-\frac{\omega}{2}\right)}{\cos\omega}-
\dfrac{\sin\gamma\left(\frac{\pi}{4}-\frac{\omega}{2}\right)}{\gamma(1-\sin\omega)}
\right]^2}
\label{transeqL1}
\end{eqnarray}
 for $\tilde{a}_1 \neq 0$ and 
 \begin{eqnarray}
\hspace{-.5cm}&&\dfrac{\rho}{\tilde{a}}\cos\gamma\frac{\pi}{2}=
\frac{1-\gamma^2}{\gamma}\sin\gamma\frac{\pi}{2} + P_s\left(
\dfrac{2\cos\gamma\omega}{\sin2\omega}-
\dfrac{\sin\gamma\omega}{\gamma\sin^2\omega}\right)
\label{transeqL1_1int}
\end{eqnarray}
for $\tilde{a}_1 = 0$.

Using the expansion of the total wave function~(\ref{Psi}) one can 
obtain a system of hyper-radial 
equations~\cite{Kartavtsev07,Kartavtsev16,Kartavtsev19} for 
the channel functions $ f_n(\rho) $, 
\begin{equation}
\label{system1}
\left[\frac{d^2}{d \rho^2} - V_n(\rho ) + E \right] f_n(\rho) - 
\sum_{m \neq n}^{\infty}\left[P_{nm}(\rho) - Q_{nm}(\rho)
\frac{d}{d\rho} - \frac{d}{d\rho}Q_{nm}(\rho) \right] f_m(\rho) = 0 \ , 
\end{equation}
where the coupling terms are defined as 
$Q_{nm}(\rho) = \displaystyle 
\int \sin^2{2\alpha} \, d\alpha \, d \hat{\mathbf x} d \hat{\mathbf y} 
\Phi_n \frac{\partial\Phi_m}{\partial\rho} $, 
$ P_{nm}(\rho) = \displaystyle 
\int \sin^2{2\alpha} \, d\alpha \, d \hat{\mathbf x} d \hat{\mathbf y}
\frac{\partial\Phi_n}{\partial\rho}\frac{\partial\Phi_m}{\partial\rho} $ 
and the effective channel potentials are 
\begin{equation}
\label{Vef}
V_n(\rho ) = \frac{\gamma_n^2(\rho) - 1/4}{\rho^2} + P_{nn}(\rho) \ . 
\end{equation} 
The analytical expressions were used for calculation matrix elements 
$Q_{nm}$ via $ \varepsilon_n= \gamma^2_n(\rho ) $, 
\begin{eqnarray}
\label{Qanal}
\hspace{-1cm}
&&Q_{mn} = \left( \varepsilon_n - \varepsilon_m \right)^{-1} \sum_{i=1}^3
\dfrac{\Xi_i^{mn} }{\tilde{a_i}}\sqrt{ \frac{\partial \varepsilon_n}
{\partial \lambda_i} 
\frac{\partial \varepsilon_m}{\partial \lambda_i}}\, ,  \\  
\label{Pnm_anal1}
\hspace{-1cm}
&&P_{nm} = Q_{nm}  \left[ \frac{ \frac{d\varepsilon_m}{d\rho} + \frac{d\varepsilon_n}{d\rho}}{\varepsilon_m - \varepsilon_n} \right]+
\frac{1}{2}\sum_{i=1}^3 \dfrac{\Xi_i^{mn}\sqrt{ \frac{\partial \varepsilon_m}{\partial \lambda_i} 
\frac{ \partial \varepsilon_n}{\partial \lambda_i}}}{\tilde{a_i}(\varepsilon_n - \varepsilon_m)}
\left[ \dfrac{d}{d\rho}\left\{ \log \left(\dfrac{\partial \varepsilon_n}{\partial \lambda_i}\right)\right\}-\dfrac{d}{d\rho}\left\{ \log\left( \dfrac{\partial \varepsilon_m}{\partial \lambda_i}\right)\right\}\right]\, ,\\
\label{Pnn_anal1}
\hspace{-1cm}
&&P_{nn} = -\dfrac{1}{6} 
\dfrac{d^3 \varepsilon_n}{d\rho^3}/\dfrac{d \varepsilon_n}{d\rho} +   
 \dfrac{1}{4}\sum_{k=1}^3 \dfrac{\partial \lambda_k}{\partial \rho}
 \left[\frac{ \partial}{ \partial\lambda_k}
 \left(\dfrac{d\varepsilon_n}{d\rho}\right) \right]^2
 / \left( \frac{\partial \varepsilon_n}{ \partial\lambda_k}
     \frac{d \varepsilon_n}{ d\rho}\right)\, ,
\end{eqnarray}
where $\lambda_i=\dfrac{\rho}{\tilde{a}_i}$,  
$\Xi_i^{mn}=\sign(c_{in} c_{im}\lim_{\alpha_i \to 
0}\varphi_{\gamma_n}^L(\alpha_i)\varphi_{\gamma_m}^L(\alpha_i))$. 
The equations~(\ref{Qanal})-(\ref{Pnn_anal1}) coincide with
analytical expressions for three-body systems with one type of 
the zero-range interaction derived 
in~\cite{Kartavtsev99,Kartavtsev06,Kartavtsev07}.
Besides, the identity 
\begin{equation}
\label{PQ}
P_{nm} (\rho) = \sum_{k = 1}^{\infty} Q_{nk} (\rho) Q_{mk} (\rho) 
\end{equation} 
could be helpful to avoid calculations of the higher order derivatives in~(\ref{Pnm_anal1}) and~(\ref{Pnn_anal1}).

As was discussed in~\cite{Kartavtsev16,Kartavtsev19}, for correct 
formulation of the three-body problem, it is necessary to examine 
the lowest-order terms of the eigenvalues' expansion in the TCP 
($ \rho \to 0 $), namely, $ \gamma_1^2(\rho ) = 
\tilde{\gamma }^2 + q \, \rho \, + O(\rho^2) $, where 
$\tilde{\gamma } = \gamma_1(0) $, $ q \equiv \dfrac{d\gamma_1^2 (\rho )}
{d\rho} \bigg|_{\rho = 0} $ that leads to singularities in $V_1(\rho ) $.
Then to fix the behaviour of the wave function for $ \rho \to 0 $, 
one have to introduce the real-valued parameter $ b $ of length dimension 
for $|\tilde{\gamma }|\le 1$ and satisfy to one of the boundary 
conditions~\cite{Kartavtsev16,Kartavtsev19} 
\begin{equation}
\label{as}
f_1(\rho) \xrightarrow[\rho \to 0]{} \left\{ 
\begin{array}{ll}
\rho^{1/2} \, \log (\rho /b)  \, , & \quad\quad\tilde{\gamma}=0;\\
\rho^{1/2} \, (\rho^{\tilde{\gamma}} - \sign (b)\, 
|b|^{2 \tilde{\gamma}}\,
\rho^{-\tilde{\gamma}})\, , & 0 < \tilde{\gamma} < 1/2;\\
\rho - b \,(1 + q \rho \log \rho) \, , & \quad\quad \tilde{\gamma}=1/2;\\
\rho^{1/2 + \tilde{\gamma} } - 
\sign (b) \, |b|^{2 \tilde{\gamma}}\, \rho^{1/2 - \tilde{\gamma} } 
\left[1 + q \rho /(1 - 2 \tilde{\gamma} ) \right] \, , 
\quad  & 1/2 < \tilde{\gamma} < 1;\\
0\, , & \quad \quad\tilde{\gamma} \ge 1.
\end{array}
\right.
\end{equation}
As a result, formulation of the three-body problem depends on particular 
values of the $\tilde{\gamma}$ and $q$, which are a function of masses 
of the particles in the system. 
The important are the critical values of masses, for which 
$\tilde{\gamma}$ are $0,\,1/2,\,1$.

\section{Results}
\begin{figure}[t]
%\begin{center}
\vskip	-1cm
 \hskip -3.6cm
  \includegraphics[width=.7\textwidth]{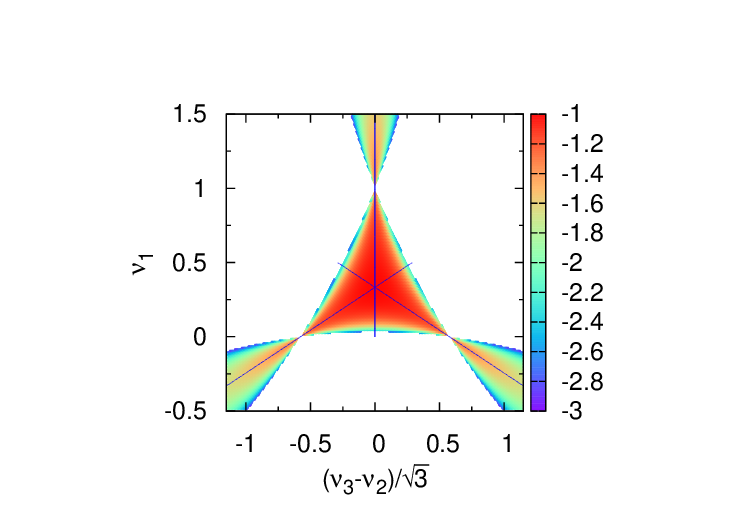}\hspace{-3.2cm}
  \includegraphics[width=.7\textwidth]{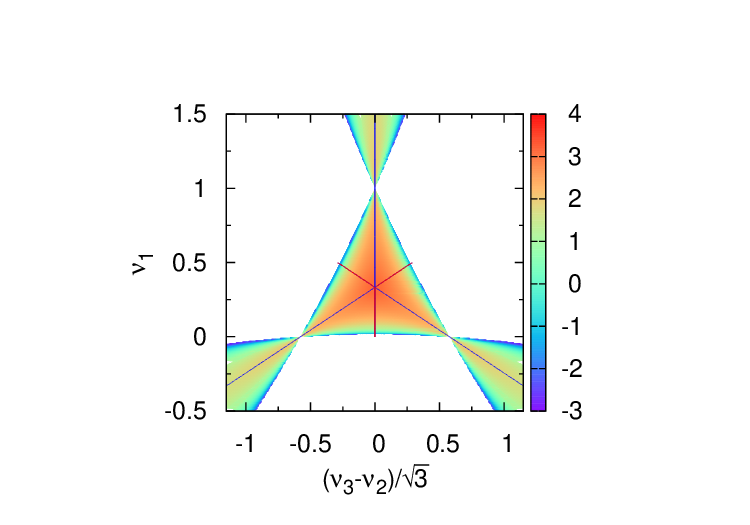}\hspace{-3.2cm}
%\end{center}
{\caption{The dependencies $ \tilde{\gamma }^2$ on the mass plane 
%$[x,y]=[\, (\nu_3-\nu_2)/\sqrt{3},\, \nu_1\,]$ 
for $L^P = 0^+$ (Left panel) and $(m/m_1)_{lb}^-$ (Right panel). 
Closed inner triangle corresponds to the three positive-mass particles, 
three open triangles correspond to system with one negative-mass 
particle and two positive-mass particles under condition $M<0$. 
The  blue  and red lines correspond to the two-component system, bosonic 
and fermionic, respectively.  
The cross of these lines corresponds to three identical particles.  
} \label{fig_tgam2L01}
\vskip	-.1cm} 
\end{figure}

\paragraph{Mass plane}	
	For arbitrary case of three particles one can use mass variables 
$\nu_i =m_i/M$, only two of which are independent as 
$\sum_i\nu_i=1$.  
It is convenient to represent the system of three particles with masses 
$m_1, m_2, m_3$ as a point on the mass plane with coordinates $[x,y]=
[\, (\nu_3-\nu_2)/\sqrt{3},\, \nu_1\,]$ as shown in
Fig.~\ref{fig_tgam2L01}. 
Then, $\nu_i$ ($i=1,2,3$) are the distances from the point 
$[x,y]$ to the lines $y=0$, $y = 1 - \sqrt{3} x$ and $y = 1 + \sqrt{3}x$
on the mass plane.
These lines form the closed triangle with vertices 
$[\, \frac{1}{\sqrt{3}},\, 0\,]$, $[\, -\frac{1}{\sqrt{3}},\, 0\,]$, 
$[\, 0,\, 1\,]$, all point inside which correspond to positive values of 
the masses, all point outside of this triangle correspond to at least one 
negative value of masses.
There are three lines $x = 0$ for $y \ge 0$, $y = 1/3 + x/\sqrt{3}$ for 
$x \le 1/\sqrt{3}$ and $y = 1/3-x/\sqrt{3}$ for $x \ge -1/\sqrt{3}$ 
presented in Fig.~\ref{fig_tgam2L01} as solid lines, corresponding to 
all possible two-component systems, which cross at the point with 
coordinates $[0,1/3]$ corresponding to three identical particles. 

\paragraph{Negative masses for two-component system}

For two-component system it is convenient to use another mass-parameter, 
namely, the mass-ratio of the identical particle to the 
distinct one, $m/m_1$, which gives the kinematic angle $\omega$ entering 
into a transcendental equations~(\ref{transcbos2})-(\ref{transc_1int}). 
One can note that, due to the property $\varphi^L(-\alpha) = (-1)^L 
\varphi^L(\alpha)$ of functions $\varphi^L_\gamma(x)$~(\ref{varphi}), 
there is a symmetry in transcendental equation~(\ref{transc_1int}), 
describing the three-body systems without interaction of identical 
particle, in respect of changing  $\omega$ on $-\omega$,~i.e., 
positive mass-ratio $m/m_1$ on negative one 
$\left( m/m_1 \right)^* = - m/m_1 \,/ (1 + 2 \, m/m_1) $. 
In  fact, for even $L$ transcendental equation~(\ref{transc_1int}) stay 
unchanged under exchange positive $m/m_1$ on negative 
$ \left( m/m_1 \right)^*$ mass ratios. 
In contrast, for odd $L$, Eq.~(\ref{transc_1int}) with $P_s=1$ 
($P_s=-1$) transforms to Eq.~(\ref{transc_1int}) with $P_s=-1$ ($P_s=1$) 
under exchange positive $m/m_1$ on negative $ \left( m/m_1 \right)^*$. 
As a result, in the absence of interaction between identical particles,
solution for two-component fermionic (bosonic) three-body system for 
negative mass ratios $ \left( m/m_1 \right)^*$ can be obtained 
from fermionic (bosonic) solution for positive mass ratio 
$m/m_1$~\cite{Kartavtsev19} for even $L$ and from the bosonic (fermionic) 
solution for positive mass ratio $m/m_1$~\cite{Kartavtsev19} for odd $L$,
respectively.  
Note that negative mass-ratio $\left( m/m_1 \right)^* $ runs values
from $0$ to $-1/2$ when $m/m_1$ runs from $0$ to $\infty$.

In the case of non-zero interaction of identical particles, 
the symmetry between positive mass-ratio $m/m_1$ and negative one 
$ \left( m/m_1 \right)^*$  disappears, and one needs to make calculation 
for full interval of the mass-ratio $-1/2 < m/m_1 < \infty$. 

Note that, the description of relative motion of three particles 
(in the center of mass frame) is well defined problem, if one consider one 
negative and two positive masses under the condition that sum of three 
masses $M<0$. 
In that case all reduced masses $\mu_i$, $\tilde{\mu}_i$ are positive and 
one can uniformly consider full interval of mass ratio 
$-1/2 < m/m_1 < \infty$. 

\paragraph{Negative masses for arbitrary three-body system}

By analogy with a two-component system, in addition to usual case of 
positive masses, one need to consider the arbitrary three-body system 
with one negative-mass particle and two positive-mass particles, when 
the sum of three masses is negative. 
System with negative masses is depicted as a point on a mass plane 
belonging to one of three open triangles, which lay between the lines 
$y=0$, $y = 1 - \sqrt{3} x$ and $y = 1 + \sqrt{3}x$ on a mass plane.

\subsection{The dependences $\tilde{\gamma}$ and $q$ on mass parameters}

\begin{figure}[t]
 \hskip -1.2cm
	\includegraphics[width=.4\textwidth]{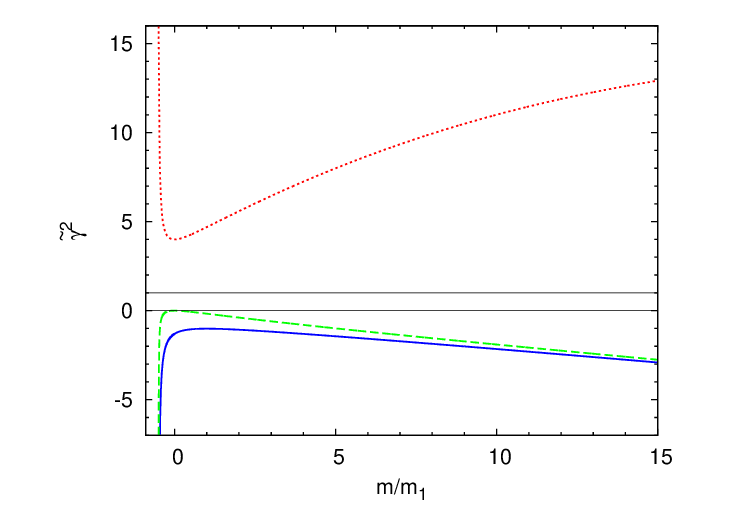}\hspace{-1.2cm}
	\includegraphics[width=.4\textwidth]{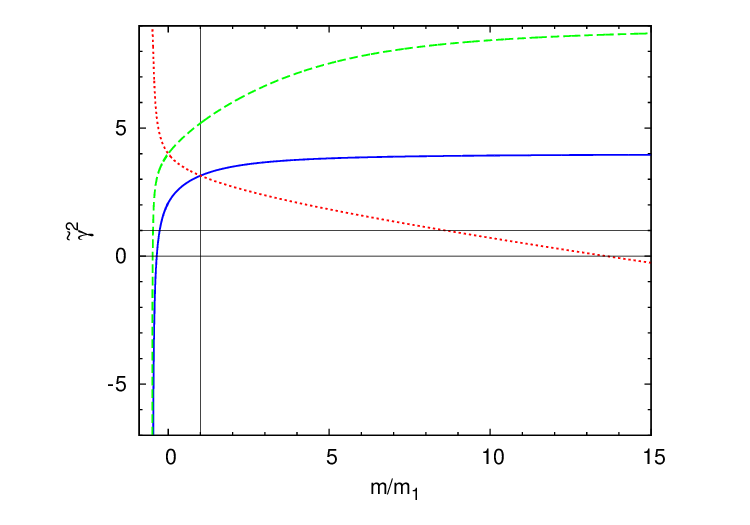}\hspace{-1.2cm}
	\includegraphics[width=.4\textwidth]{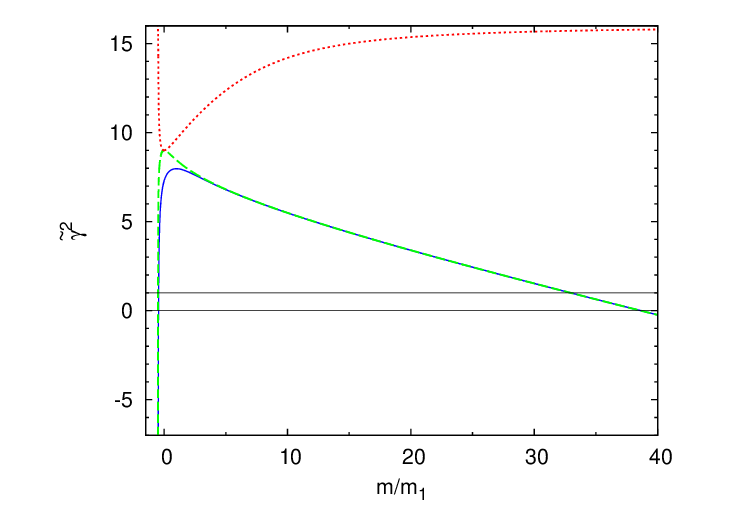}\hspace{-1.2cm}
{\caption{The dependencies $ \tilde{\gamma }^2$ on $ m/m_1 $ for two-component systems in $L = 0^+$ (Left panel), $L = 1^-$ (Middle panel), $L = 2^+$ (Right panel) states. 
Solid (blue) and dashed (green) lines correspond to bosonic systems 
with non-zero and zero interactions of identical bosons, respectively. 
Dotted (red) lines correspond to two-component fermionic system. 
The additional horisontal black line corresponds to $\tilde{\gamma }^2=1$.
Vertical (black) line in the middle panel corresponds to $m/m_1=1$. } \label{fig_tgam2_2compL012}}
\end{figure}

The calculated by using a transcendental equation~(\ref{treq}) 
dependencies $ \tilde{\gamma }^2$ on a mass plane are shown in 
Fig.~\ref{fig_tgam2L01} for $L^P=0^+$ and $(m/m_1)_{lb}^-$. 
The particular cases, when two particles are identical (bosons or 
fermions), illustrated as a solid lines on a mass plane in 
Fig.~\ref{fig_tgam2L01}, are calculated separately by solution of  
a transcendental equations~(\ref{transcbos2})-(\ref{transc_1int}) 
and presented as dependence $ \tilde{\gamma }^2$ on $m/m_1$ in 
Fig.~\ref{fig_tgam2_2compL012} for $ L = 0^+ $, $ 1^- $, $ 2^+ $. 
Note that for bosonic systems presented are the results with zero and 
non-zero interaction of identical bosons. 
The interaction of identical bosons leads to decreasing 
$\tilde{\gamma}^2$ for each $m/m_1$. 

As shown in Fig.~\ref{fig_tgam2L01} for $L^P=0^+$, $ \tilde{\gamma }^2$ 
on a mass plane has a maximum along three lines, corresponding to the 
two-component bosonic systems and reaches the maximum value with 
$|\tilde{\gamma}|\approx 1.006$ for three identical bosons.   
The presented dependence $ \tilde{\gamma }^2$ on masses for $L^P=0^+$  
confirms that $\tilde{\gamma }^2 < 0$ for all values and Efimov effect 
appears for any three-body bosonic systems. 
As shown in Fig.~\ref{fig_tgam2_2compL012}, the contribution of 
identical boson's interaction in bosonic systems moves the maximum 
of $\tilde{\gamma }^2$ from $\tilde{\gamma }^2 = 0$ for $m/m_1=0$ 
to $\tilde{\gamma }^2 \approx -(1.006)^2$ for $m/m_1=1$. 
For any fermionic system, as shown in Fig.~\ref{fig_tgam2_2compL012}, 
$\tilde{\gamma }^2 > 1$  therefore, there is no Efimov, no bound 
fermionic states for $L^P=0^+$. 
Note that two-component fermionic system can be found along the 
corresponding three lines on the mass plane for the next eigenvalue  
${\gamma }^2_2(0)$ at $\rho\to 0$, which is well separated from 
${\gamma }^2_1 (0) = \tilde{\gamma}^2$ for all masses of particles. 
 
As shown in Fig.~\ref{fig_tgam2L01} for $(m/m_1)_{lb}^-$, $ \tilde{\gamma }^2$
can take the positive and negative values depending on the masses 
of particles. 
Moreover, $ \tilde{\gamma }^2 < 1$ can be only for three-body system 
with one light (negative- or positive-mass) particle and two heavy 
positive-mass particles, for which a one-parameter dependence of a 
bound-state energies can be found by using boundary conditions~(\ref{as}). 
Note that in contrast with $L^P = 0^+$ state the eigenvalues 
${\gamma }^2_2(0)$ and ${\gamma }^2_1 (0) = \tilde{\gamma}^2$ equal  
to each other for three identical particles, and the lowest eigenvalue 
$\tilde{\gamma}^2$ for two-component system corresponds to 
bosonic system for $m/m_1 < 1$ and fermionic one for $m/m_1>1$,
shown by blue and red lines in Fig.~\ref{fig_tgam2L01}, respectively.
It can be confirmed also by two-component calculation presented 
in Fig.~\ref{fig_tgam2_2compL012}. 
As explained in above paragraph, in the case of zero interaction of 
identical particles, there is symmetry in respect of changing positive 
mass-ratio $m/m_1$ on negative one $\left( m/m_1 \right)^* $ of 
transcendental equation~(\ref{transc_1int}) that confirm the coincidence  
$\gamma^2$ for fermionic and bosonic systems with odd $L$ for $m/m_1=0$ 
shown in Fig.~\ref{fig_tgam2_2compL012}.
The interaction of identical bosons leads to changing $m/m_1$, for which 
$\tilde{\gamma}^2$ for bosonic and fermionic systems equal to each other, 
from $m/m_1=0$ to $m/m_1=1$ and to decreasing $\tilde{\gamma}^2$ for 
large $m/m_1\to\infty$ from $\tilde{\gamma}^2 \to 9$ to $\tilde{\gamma}^2 \to 4$ . 
\begin{figure}[t!]
 \hskip -1cm
	\includegraphics[width=.55\textwidth]{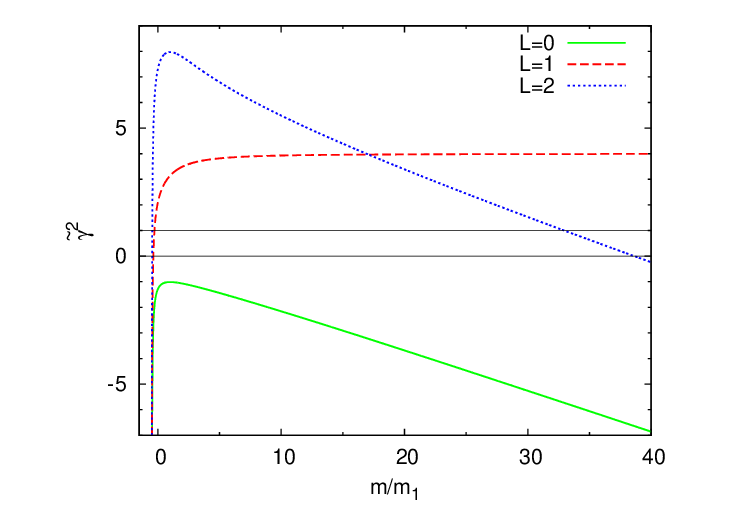}\hspace{-1cm}
	\includegraphics[width=.55\textwidth]{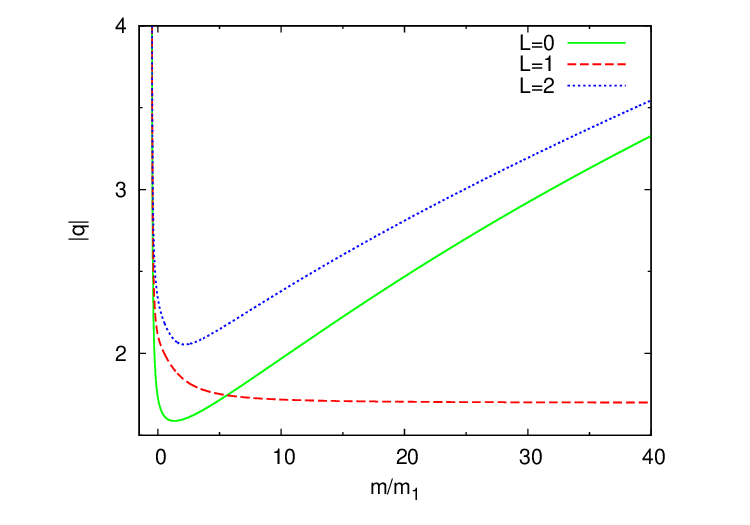}\hspace{-1cm}
 {\caption{The dependencies $ \tilde{\gamma }^2 $ (Left panel) and 
 $ q $ (Right panel) on $ m/m_1 $ for two-component bosonic system in  
 $L = 0^+, \, 1^-,\, 2^+$ states with non-zero interparticle interactions  
 are plotted by solid (green), dashed (red) and dotted (blue) lines, 
 respectively.} 
 \label{fig_tgam2q2compL012}}
\end{figure}

Analogously, for $L^P=2^+$ $ \tilde{\gamma }^2 < 1$ can be only for 
three-body system with one light (negative- or positive-mass) particle 
and two heavy positive-mass particles, for which the one-parameter 
dependence on $b$ of three-body bound states or even Efimov states can be found. 
For two-component system, as shown in Fig.~\ref{fig_tgam2_2compL012}, 
it is satisfied for large enough positive and negative $m/m_1$ for 
bosonic system. 
But for any fermionic system, as shown in Fig.~\ref{fig_tgam2_2compL012}, 
$\tilde{\gamma }^2 > 1$, therefore, there is no Efimov, no bound 
fermionic states for $L^P=2^+$. 

The dependencies $ \tilde{\gamma }^2 $ and $ |q| $ on $ m/m_1 $ for 
two-component bosonic system for $ L \le 2 $ (note that $ q > 0 $ for 
$ a < 0 $ and $ q < 0 $ otherwise) are presented in 
Fig.~\ref{fig_tgam2q2compL012}.

\subsection{Critical mass-ratios }

It was figured out that an additional three-body parameter should be 
introduced for correct formulation of the problem if $ \tilde \gamma^2 < 1$ 
and it is necessary to distinguish $ \tilde \gamma^2 < 0 $ (Efimov effect), 
$ 0\le \tilde \gamma < 1/2 $ and $ 1/2 < \tilde \gamma < 1 $. 
Thus, one needs to determine the critical mass-ratio values  $\mu_r$, 
$\mu_e$ and $\mu_c$, for which $\tilde\gamma= 1,\, 1/2,\, 0$, 
respectively, for the mass-ratio intervals $0 < m/m_1 < \infty$ and $-1/2 < m/m_1 < 0$ separately. 
As follows from Eq.~(\ref{transcbos2}), these values can be obtained 
from the equation 
\begin{equation} \label{mucrit}
\dfrac{\varphi^{L + 1}_{ \tilde\gamma} (\pi/2)}
{\left[\varphi^{L }_{ \tilde\gamma} (\pi/2)\right]^2}
 \left[ 
\varphi^{L + 1}_{ \tilde\gamma} (\pi/2) - 
2(-1)^L \dfrac{\varphi_{\tilde\gamma}^L(\omega)}
{\sin 2\omega } \right] - 
32 \left[ \dfrac{\varphi_{\tilde\gamma}^L(\frac{\pi}{4}-\frac{\omega}{2})}
{\cos \omega \ \varphi^{L }_{ \tilde\gamma} (\pi/2)} \right]^2 =0
\end{equation}
for three-body bosonic system with interactions between all three particles.
The obtained equation does not depend on a value ${\tilde{a}_1}/{\tilde{a}}\neq 0$. 
For the cases $\tilde{a}_1=0$ (for non-interacting identical particles), as follows 
from Eq.~(\ref{transc_1int}), the critical mass-ratios obeys 
to equation   
\begin{equation} \label{mucrit_1int}
\dfrac{\varphi^{L + 1}_{ \tilde\gamma} (\pi/2)}{\varphi^{L }_{ \tilde\gamma} (\pi/2)}-
\frac{2 (-)^L P_s}{\sin 2\omega} \dfrac{\varphi^L_{\tilde\gamma}(\omega)}{\varphi^{L }_{ \tilde\gamma} (\pi/2)}=0\, .
\end{equation}

%\paragraph{System in the sector $ L^P = 0^+ $} 
For particular values $ L^P = 0^+ $, Eqs.~(\ref{mucrit}) and~(\ref{mucrit_1int}) have a form
\begin{equation}
\tilde\gamma\cos\tilde\gamma\frac{\pi}{2}
\left(\tilde\gamma\cos\tilde\gamma\frac{\pi}{2}-\dfrac{2\sin\tilde\gamma\omega}{\sin2\omega}\right)=
8\dfrac{\sin^2\tilde\gamma\left(\frac{\pi}{4}-\frac{\omega}{2}\right)}{\cos^2 \omega}
\end{equation} 
for bosonic system with $\tilde{a}_1 \neq 0$ and 
\begin{equation}
\tilde\gamma\cot\tilde\gamma\frac{\pi}{2}=P_s
\dfrac{2\sin\tilde\gamma\omega}{\sin2\omega\sin\tilde\gamma\frac{\pi}{2}}
\end{equation} 
for $\tilde{a}_1 = 0$. 
As the $\tilde{\gamma}^2 < 0$ ( $\tilde{\gamma}^2 \ge 4 $) for bosonic 
(fermionic) system, the critical values do not exist. 
Therefore, for bosonic ($P_s=1$) and fermionic ($P_s=-1$) systems it is 
of interest to find the absolute value of $\tilde\gamma$ 
($\kappa=|\tilde{\gamma}|$) and just a value of $\tilde\gamma$, 
respectively, for important mass ratios, namely, $m/m_1=0$ ($\omega=0$) 
and $m/m_1=1$ ($\omega=\dfrac{\pi}{6}$).
For the bosonic system with $\tilde{a}_1 \neq 0$,  
$\kappa \approx 1.139759687250$ is a solution of 
$\kappa^2\cosh\dfrac{\kappa\pi}{2} = 4$ for $m/m_1=0$,
$\kappa \approx 1.0062378251$ is a solution of 
$\kappa\cosh\dfrac{\kappa\pi}{2}=\dfrac{8}
{\sqrt{3}}\sinh\dfrac{\kappa\pi}{6}$ for three-identical particles and 
$\kappa \approx 2.30610632642$ is a solution of 
$\kappa\cosh\dfrac{\kappa\pi}{2}=-\dfrac{4}{\sqrt{3}} \sinh 
\dfrac{\kappa\pi}{6}$ for two types of particles with $m/m_1 = 1$. 
For the bosonic system with $\tilde{a}_1 = 0$, $\tilde\gamma =0$ for 
$m/m_1=0$ and $\kappa \approx 0.4136973236560$ is a solution of 
$\kappa\cosh \dfrac{\kappa\pi}{2} = \dfrac{4}{\sqrt{3}} 
\sinh\dfrac{\kappa\pi}{6}$ for $m/m_1 = 1$.
For the fermionic system,  $\tilde\gamma = 2$ for $m/m_1 = 0$ and 
$\tilde\gamma =2.1662219766$ is a solution of 
$\tilde\gamma\cot\dfrac{\tilde\gamma\pi}{2} = -\dfrac{4}{\sqrt{3}} 
\sin \dfrac{\tilde\gamma\pi}{6} / \sin\dfrac{\pi\tilde\gamma}{2}$ 
for $m/m_1 = 1$.
%-----------------------------------------------------------------------------
\begin{table}[t]
\caption{The critical mass-ratio values $ \mu_r $, $ \mu_e $, and 
$ \mu_c $ corresponding to $ \tilde\gamma = 1$, $ 1/2 $, and $ 0 $ for 
two-component three-body system with $ L = 1,\ldots,5 $ and 
$ \mathrm{P} = (-)^L $.
In the first (second) row of each (even) $L$ presented are negative 
(positive) values $ \mu_r $, $ \mu_e $, and $ \mu_c $ for bosonic 
system with ($\tilde{a}_1 \neq 0$) and without ($\tilde{a}_1 = 0$) 
interactions of identical bosons.
In the second row of odd $L$ presented are positive $ \mu_r $, 
$ \mu_e $, and $ \mu_c $ for fermionic system.
In the case of zero interaction of identical particles 
($\tilde{a}_1 = 0$) the calculated values $ \mu$ in the first and 
second rows of each $L$ correspond to the same value of 
corresponding $|\omega|$ but with opposite sign, therefore, connected 
by $ \mu^* = -\mu/ (1+2\mu) $.	
\vspace{-.5cm}} 
\label{tab1}
\begin{center}
\begin{tabular}{c|c|cc|cc|cc}
\multicolumn{2}{c}{$ $} & \multicolumn{2}{c}{$\mu_r $}  & 
\multicolumn{2}{c}{$\mu_e $} &  \multicolumn{2}{c}{$\mu_c $} \\
$ L $ & $ b/f $ & $\tilde{a}_1 \neq 0$ & $\tilde{a}_1 = 0$ 
& $\tilde{a}_1 \neq 0$ & $\tilde{a}_1 = 0$ 
& $\tilde{a}_1 \neq 0$ & $\tilde{a}_1 = 0$\\
\hline
\multirow{2}{*}{$1$} & $b$ & -0.266635 & -0.472583 & -0.340709 & -0.480489 & -0.356996 & -0.482278\\
			         & $f$ &    -      & 8.6185770 &    -      & 12.313099 &    -      & 13.606966\\        
\hline
\multirow{2}{*}{$2$} & $b$ & -0.446036 & -0.492526 & -0.452345 & -0.493369 & -0.454155 & -0.493611\\
			         & $b$ & 32.947471 & 32.947612 & 37.198846 & 37.198933 & 38.630084 & 38.630158\\
\hline
\multirow{2}{*}{$3$} & $b$ & -0.475304 & -0.496457 & -0.476792 & -0.496667 & -0.477251 & -0.496732\\
			         & $f$ &    -      & 70.070775 &    -      & 74.510074 &    -      & 75.994494\\        
\hline
\multirow{2}{*}{$4$} & $b$ & -0.485696 & -0.497921 & -0.486220 & -0.497996 & -0.486387 & -0.498020\\
			         & $b$ & 119.731217& 119.731217& 124.254840& 124.254840& 125.764636& 125.764636\\
\hline
\multirow{2}{*}{$5$} & $b$ & -0.490630 & -0.498629 & -0.490861 & -0.498663 & -0.490935 & -0.498673\\
			         & $f$ &    -      & 181.866438&    -      & 186.434684 &    -      & 187.958355\\        
\end{tabular}
\end{center}
\vspace{-.5cm}
\end{table}

%\paragraph{System in the sector $ L^P = 1^- $} 
For particular values $ L^P = 1^- $, as follows from Eq.~(\ref{mucrit}) 
and Eq.~(\ref{mucrit_1int}), the mass-ratio values $ \mu_c $, $ \mu_e $ 
and $ \mu_r $ corresponding to the conditions  $ \tilde \gamma = 0 $, 
$ \tilde \gamma = 1/2 $ and $ \tilde \gamma = 1 $, respectively, are 
given by the equations (for corresponding $ \omega_c $, $ \omega_e $, 
and $ \omega_r $, where $\sin\omega=\dfrac{\mu}{1+\mu}$)
\begin{subequations}
\label{mucrL1a}
\begin{equation}
\frac{\pi^2}{4}\sin2\omega_c+\pi-\pi\omega_c\cot\omega_c=16\tan\omega_c
\left(1-\frac{\pi-2\omega_c}{4}\cot\frac{\pi-2\omega_c}{4}\right)^2\, ,
\end{equation}
\begin{equation}
\frac{9}{32}\sin2\omega_e+\frac{3}{4\sqrt{2}}\sin\frac{\omega_e}{2} \tan\frac{\omega_e}{2}=4\tan\omega_e
\left(\sin \frac{\pi-2\omega_e}{8}\tan\frac{\pi-2\omega_e}{8}\right)^2\, ,
\end{equation}
\begin{equation}
\sin 2\omega_r -\cos\omega_r+\dfrac{\omega}{\sin\omega_r}+ \frac{(\pi-2\omega_r-2\cos\omega_r)^2\tan\omega_r}{2(-1+\sin\omega_r)}=0
\end{equation}
\end{subequations}
for $\tilde{a}_1 \neq 0$ and 
\begin{subequations}
\label{mucrL1a0}
\begin{equation}
P_s\ \frac{\pi^2}{4}\sin2\omega_c+\pi-\pi\omega_c\cot\omega_c=0\, ,
\end{equation}
\begin{equation}
P_s\ \frac{9}{32}\sin2\omega_e+\frac{3}{4\sqrt{2}}\sin\frac{\omega_e}{2} \tan\frac{\omega_e}{2}=0\, ,
\end{equation}
\begin{equation}
P_s\ \sin 2\omega_r -\cos\omega_r+\dfrac{\omega_r}{\sin\omega_r}=0
\end{equation}
\end{subequations}
for  $\tilde{a}_1 = 0$. 
Note that, as shown in the above equations, interaction of identical 
bosons leads to non-zero right-hand side of the corresponding equations. 

Numerical values of $ \mu_r $, $ \mu_e $, $ \mu_c $ for 
$\tilde{a}_1 \neq 0$ and  $\tilde{a}_1 = 0$, calculated by 
using~(\ref{mucrit})) and~(\ref{mucrit_1int})) (or by~(\ref{mucrL1a}) 
and~(\ref{mucrL1a0}) for $(m/m_1)_{lb}^-$), respectively, are listed in 
Table~\ref{tab1} for $ L = 1,\ldots,5 $. 
The calculations show that for bosonic systems the critical mass 
ratios as well as the three-body bound states exist for negative and 
positive $m/m_1$ for even $L$ and only for negative $m/m_1$ for
odd $L$. 
Analogously, for fermionic systems the critical mass ratios exist only 
for positive $m/m_1$ and odd $L$. 
In the case of zero interaction of identical bosons, the three-boson's 
spectrum for negative $(m/m_1)^*$ can be obtained from our previous 
investigation for fermionic systems with $(m/m_1) > 0$~\cite{Kartavtsev19}, 
where $ (m/m_1)^* = - (m/m_1) \ / [1+2 \  (m/m_1) ] $. 
The positive critical $m/m_1$ for $\tilde{a}_1=0$ was already calculated 
in~\cite{Kartavtsev19}.
Note that, as shown in Table~\ref{tab1}, for bosonic systems the 
positive critical values of the mass-ratios with and without interaction 
of identical bosons are almost coincides with each other, while 
the negative critical values are significantly modified, namely, the 
absolute values of the critical mass ratios are decreasing in that case.

\section{Conclusion}
  
The correct formulation of the three-body problem for two-component system 
with zero-range interactions of two types is done.
Besides the typical case of three positive masses, the case of one negative 
and two positive masses (provided the sum of the masses is negative) is 
investigated. 

The mass-ratio dependences of $\tilde{\gamma}$ and $q$ determining the wave 
function in the triple collision point are calculated. 
The critical values of the mass ratio $\mu_r$, $\mu_e$, $\mu_c$ ($\tilde\gamma = 1,\,1/2,\,0$, respectively), which split
the mass ratios into regions, where the three-body Hamiltonian is 
unambiguously determined in different way, are obtained in $L^P$ sectors.
More precisely,  the critical values $\mu_c$ indicate an occurrence 
of the Efimov effect and $\mu_r$ indicates where an additional 
parameter $b$ should be introduced to unambiguously formulate the 
problem. 

The calculation shows that including the interaction between identical particles 
slightly modifies the results for positive mass ratio and gives a
significantly different result for the negative mass ratio. 
If there is no interaction between identical particles then it appears 
that there is a correspondence between energy spectra for the positive 
mass ratio $m/m_1$ and negative mass ratio $m^*/m^*_1$  provided the 
relation $m^*/m^*_1 = - m/m_1 / (1 + 2 m/m_1)$ is valid.  
Particularly, under this relation, for odd $L$, the spectrum of 
fermionic (bosonic) problem for positive $m/m_1$ coincides with the 
spectrum of bosonic (fermionic) problem for negative $m^*/m^*_1$, 
while for even $L$ the spectra of bosonic problem for positive and 
negative masses are the same.

\bibliographystyle{unsrt}
 \bibliography{fermions,ferm_zrm,2comp,neg_mass}
\end{document}